\documentclass[aps,prl,twocolumn,superscriptaddress,longbibliography]{revtex4-2}

\usepackage{amsmath,amssymb,amsthm}
\usepackage{graphicx}
\usepackage[percent]{overpic}
\usepackage{bm}          
\usepackage{xcolor}
\usepackage{dcolumn}
\usepackage{natbib}
\usepackage{physics}
\usepackage{microtype}
\usepackage{comment}
\usepackage{hyperref}
\setcitestyle{numbers,sort&compress}

\begin{document}

\title{Statistics of noise induced desynchronization}

\author{Ayushi Suman}
\email{ayushishuman@gmail.com}
\author{Sarika Jalan}
\email{sarikajalan9@gmail.com}
\affiliation{Department of Physics, Indian Institute of Technology Indore, Khandwa Road, Simrol, Indore-453552, India}

\date{\today}

\begin{abstract}

Itô formalism overcomes the limitations of the Ott–Antonsen {\it ansatz} by providing an elegant framework to describe finite-size effects in noisy coupled oscillator systems. However, existing analyses have been restricted for characterizing fluctuations near second-order phase transitions. 
In this Letter, we investigate, for the first time, fluctuation induced first-order phase transition near a fold (saddle-node) bifurcation in noisy oscillators. Applying Itô’s lemma to the Kuramoto-Daido order parameters yields an exact finite-size description in terms of a hierarchy of coupled stochastic differential equations, thereby enabling the investigation of critical dynamics that were previously inaccessible. 
Renormalization group analysis shows that the scaling of the mean escape time is consistent with the noisy saddle-node universality class.
Notably, the scaling remains robust even where the popular Ott-Antonsen {\it{ansatz}} fails, thereby connecting the deterministic loss of stability to the lifetime of synchrony.

\end{abstract}

\maketitle

\paragraph{\bf{Introduction:} }
Coupled oscillators provide a fundamental framework in nonlinear physics for modelling diverse natural and engineered systems, from neuronal networks and biological rhythms to power grids and chemical oscillations \cite{Dorfler2014,Motter2013,Glass2001,Jimenez2022},
offering insights into emergent collective phenomena such as synchronization, clustering, and nonequilibrium phase transitions.
In finite populations of $N$ oscillators,  
collective synchrony can exhibit fluctuations that are absent in the thermodynamic description. Away from a  transition, fluctuations in the synchronization order parameter typically typically scale as \(\sqrt{N}\), consistent with the central limit theorem \cite{Daido1990}. Near the onset of synchronization, however, correlations among oscillators can modify this scaling, affecting both the magnitude of the fluctuations and their characteristic timescales. These finite-size effects have been systematically investigated in the vicinity of continuous (second-order) synchronization transitions \cite{Hong2015,Leon2019,Choi2013,Son2010}. 
 
\begin{figure}[ht]
    \centering
\includegraphics[width=0.47\textwidth]{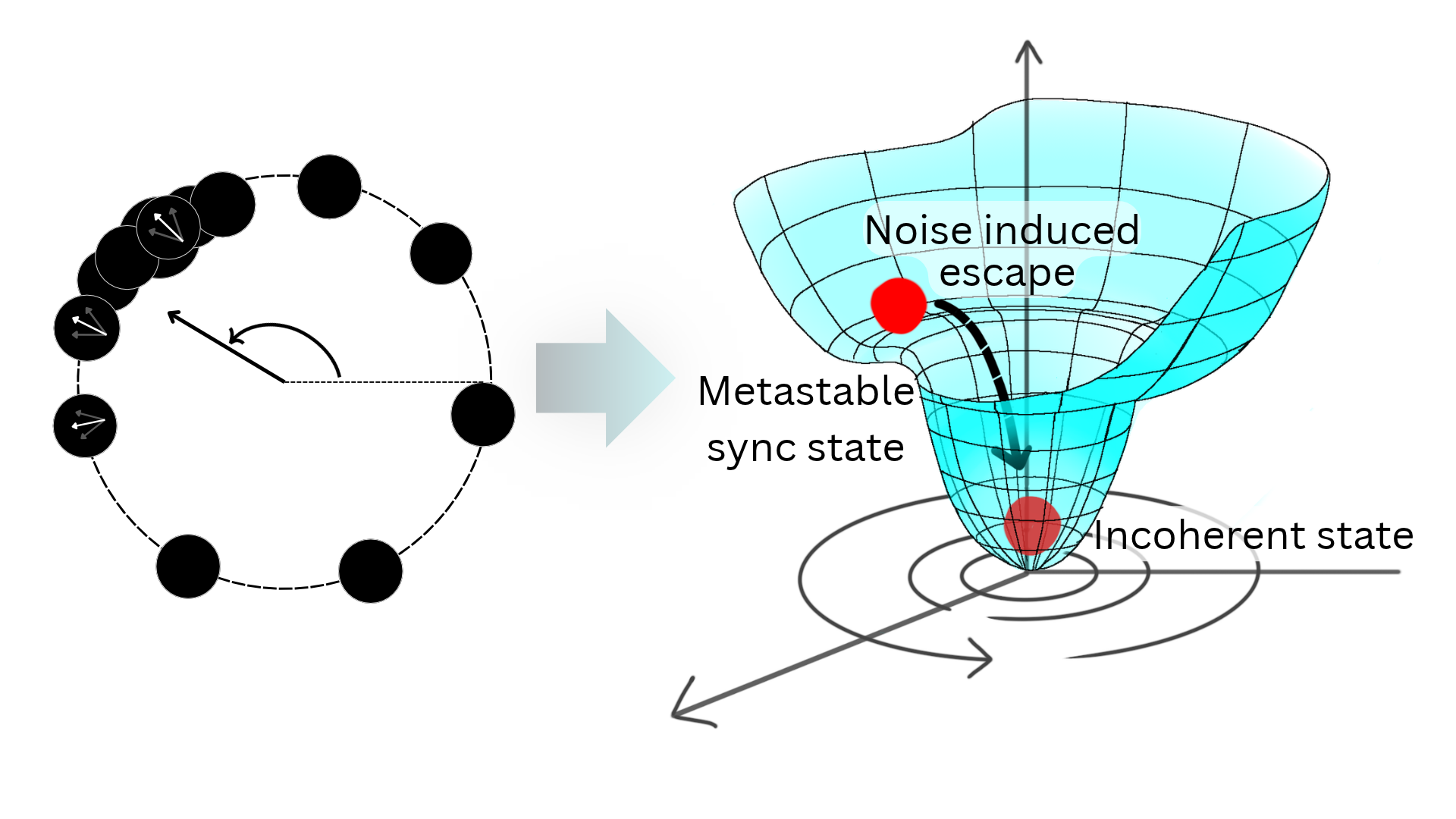}
    \caption{\textbf{Schematic representation of noise induced desynchronization:} (Left) A population of oscillators characterized by order parameter amplitude ($R$) and collective phase ($\psi$). (Right) Qualitative effective potential landscape depicting noise induced escape from the metastable synchronized state across the potential barrier towards the incoherent state.}
    \label{schematic}
\end{figure}

However, synchronization transitions can also occur abruptly, as demonstrated by theoretical \cite{Gomez2011,Zhang2013,PenJi2013,ArolaFernandez2022}, empirical and experimental studies \cite{Leyva2012,Kumar2015,Joseph2024,ESProximity2025,Lee2025,Khatun2026} of explosive synchronization \cite{Jalan_rev2023,Lee2_2025}. 
Several extensions of coupled oscillator models
are known to yield discontinuous synchronization transitions \cite{DSouza2019, Skardal2020, Jalan2019, Jalan2022, Suman2024}. Combined with intrinsic frequency heterogeneity, these extensions can generate a fold (saddle-node) bifurcation at a parameter value distinct from the threshold at which the incoherent state loses stability \cite{Suman2026}. 
Near the fold, the synchronized solution is metastable (Fig.~\ref{schematic}); finite-\(N\) fluctuations can eventually induce 
an abrupt loss of synchrony \cite{Suman2024}. 
Consequently, the escape (first-passage) time constitutes a key observable for quantifying fluctuation driven desynchronization via its asymptotic scaling with system size \(N\), noise intensity \(\sigma\), and the distance to the fold.
Although the conditions under which abrupt (de)synchronization transition occurs has been extensively investigated, their statistical and theoretical characterization in finite populations remains comparatively less explored, particularly in the vicinity of the loss of stability of the synchronized state.

In this Letter, for the first time, we characterize the statistics of desynchronization and establish finite-size scaling relations through theory and numerical simulations in a finite population of noisy heterogeneous Kuramoto oscillators. 
In the thermodynamic limit, the popular Ott–Antonsen (OA) {\it ansatz} provides an exact low-dimensional reduction of the dynamics \cite{Ott2008} by relating Fourier moments of the phase distribution in terms of the first moment.  Additive phase noise, however, affects the relaxation of these modes differently and the OA manifold is no longer invariant. 
The collective dynamics is then described by an infinite hierarchy of ordinary differential equations in the $N \to \infty$  limit \cite{Tyulkina2018}. At finite population size, the empirical order parameters themselves fluctuate, yielding a stochastic hierarchy with state-dependent noise covariances \cite{Buendia2025}. Although these developments provide a framework for analyzing finite populations, it remains unclear how deviations from the OA manifold affect the scaling laws near a fold bifurcation. In particular, the validity of OA based critical scaling must be reassessed when the collective dynamics are subject to multiplicative noise, an effect neglected in previous analyses of second-order critical scaling \cite{Buendia2025}. 
Moreover, to our knowledge, noise induced escape from a metastable synchronized state is yet to be investigated, where the state dependent nature of the fluctuations is expected to play a crucial role.

By treating the empirical Kuramoto–Daido order parameters as stochastic variables, we apply Itô’s lemma to derive their exact finite $N$ evolution hierarchy and noise covariances. We study the resulting hierarchy at two levels of approximation. First, by imposing the OA relations we obtain a stochastic equation for the synchronization amplitude, retaining both the state dependent noise and the finite-size Itô drift. 
The renormalization group (RG) analysis, following Hathcock \& Sethna \cite{Hathcock2021}, shows that the mean escape time obeys the scaling law characteristic of the universality class of noisy saddle-node bifurcations. 
Moreover, the first-passage time distribution exhibits a crossover from approximately exponential statistics in the high-barrier (Kramer's) regime to an approximate Gaussian statistics on the deterministic side of the fold. 
Second, we establish 
the robustness of this scaling by retaining the second circular cumulant, a degree of freedom which describes the leading deviation from the OA manifold. 
Previous studies \cite{Buendia2025} do not take into account the multiplicative noise arising in the evolution equation of the macroscopic order parameter, whereas we keep this term and hence our result are more accurate than those achieved previously.

\paragraph{\bf{Model:}}
Consider a system of heterogeneous phase oscillators coupled through a nonlinear mean-field and subject to a Gaussian white noise:
\begin{equation}
    d{\theta_i} = (\omega_i + F[\theta_i, \{ Z_k\}])dt + \sigma dW_i(t),
    \label{eq_model_mf}
\end{equation}
where $Z_k (t) = R_k(t) e^{\iota \psi_k}$ are the $k^{th}$ order parameter with amplitude $R_k$ quantifying a $k-$cluster synchronized state. Therefore, $R_1 \equiv R$ denotes a 1-cluster state with $\psi_1 \equiv \psi$ depicting its the mean phase. $dW_i(t)$ is a standard Brownian motion. $\omega_i$ is the quenched frequency of $i^{th}$ oscillator sampled from a distribution $g(\omega)$. The imaginary unit $\sqrt{-1}$ is denoted as $\iota$ and must be distinguished from the index $i \in \mathbb{I}$ of the oscillators (with the indexing set $\mathbb{I} = \{1,2, \dots, N\}$). 
Here, we restrict to a first harmonic interactions, i.e., $F$ depends only on $e^{\iota \theta}$ and not on any higher modes, which could otherwise produce multiple stable clustered states. Consequently, the observed steady state is a one cluster metastable state characterized by $R$ and $\psi$.
A coupling function $F$ that involves higher order $Z_k$ terms arises inevitably from applying phase reduction to the mean-field Ginzberg–Landau equation \cite{Leon2019}, which in a second-order phase reduction 
gives $ F[\theta_i, \{ Z_k \}] = \text{Im}[e^{-\iota \theta_i}(K Z_1 + K_2 Z_2 Z_1^*)]$  \cite{Skardal2020},
where $K$ and $K_2$ denote the strength of pairwise and triadic couplings, respectively. Such a coupling function alters the macroscopic bifurcation picture and facilitates a study of the synchronization transitions away from incoherence. 
For the Kuramoto-Daido order parameters \cite{Strogatz2000} defined as
$Z_k (t) = N^{-1}\sum_{i\in \mathbb{I}} e^{\iota k \theta_i(t)}$ 
the model (1) can be written in a summation form 
\begin{align}
    \dot{\theta_i} = \omega_i &+ \frac{K}{N}\sum_{j=1}^N \sin(\theta_j - \theta_i) \nonumber \\ &+ \frac{K_2}{N^2} \sum_{j.k=1}^N \sin(2\theta_j - \theta_k - \theta_i) + \sigma \eta_i(t),
    \label{eq_model_discrete}
\end{align}
where $\eta_i (t) = \frac{dW_i (t)}{dt}$ (in the It\^o interpretation) are uncorrelated Gaussian noises such that $ \langle \eta_i(t) \eta_j (t) \rangle = \delta_{ij}\delta(t-t')$. 
Previous studies on the noisy Kuramoto models have been confined to $N \to \infty$ limit and to purely pairwise interactions \cite{Gupta2014,Tyulkina2018,Campa2023,Buendia2025}. Of notable works, Tyulkina et. al. \cite{Tyulkina2018} demonstrated that the solutions of the model form an infinite hierarchy of equations in the moment space $Z_k = \langle e^{\iota k \theta} \rangle$. They introduced circular cumulants, related to the Kuramoto–Daido moments through a triangular invertible transformation, providing an alternative representation of the moment hierarchy in which low-dimensional approximations can be systematically constructed by exploiting the smallness of higher-order cumulants in the weak-noise limit. More recently, Buend\'ia employed a Dean-Kawasaki formalism to characterize the finite-$N$ fluctuations induced by weak additive noise \cite{Buendia2025}. These studies are restricted to, first, the systems depicting second order continuous phase transitions, and second,  investigations near incoherent state yielding additive contribution of the noise in resulting reduced description. In the present work, we investigate the stochastic fluctuations near first-order discontinuous transition from the synchronized state. 
The combined effects of frequency heterogeneity and three-body interactions generate a saddle-node (fold) bifurcation away from the incoherent state, leading to a discontinuous transition near a vanishing potential barrier. Consequently, fluctuations amplitude cannot be directly measured. We analyze the resulting abrupt desynchronization at the fold in the presence of a small stochastic noise.  
This interplay between abrupt desynchronization and critical dynamics near the fold also draws a connection to mixed-order phase transitions, where a discontinuous jump in the order parameter exists in a region of scale invariance \cite{Korbel2025}. This connection further motivates examining the characteristic timescales and finite-size fluctuations near the loss of synchrony.

\paragraph{\bf{Itô  formalism:}}
To obtain a mesoscopic description of \eqref{eq_model_discrete} we apply It\^o's lemma to the Kuramoto-Daido order parameters.
Since the $\theta_i$ are driven by white noise, a second-order term survives in the expansion:
\begin{equation}
  dZ_k=\frac{\iota k}{N}\sum_{i=1}^{N}e^{\iota k\theta_i}\,d\theta_i+\frac{\iota^2k^2}{2N}\sum_{i=1}^{N}e^{\iota k\theta_i}\,(d\theta_i)^2.
  \label{eq:ito_zk}
\end{equation}
With $h\equiv KZ_1+K_2Z_2Z_1^{*}$ the coupling is $F=\mathrm{Im}(he^{-\iota\theta_i})$, 
and the It\^o rules give $(d\theta_i)^2=\sigma^2dt$ (the $dW_i\,dt$ and $dt^2$ cross terms are of higher order). Inserting $d\theta_i=(\omega_i+F)\,dt+\sigma\,dW_i$ into ~\eqref{eq:ito_zk}, and with $H(t) = hZ_{k-1}-h^{*}Z_{k+1}$, we get

\begin{equation}
dZ_k = \Bigg[ {\iota k\,\Omega_k} + \frac{k}{2} H - \frac{\sigma^2 k^2}{2}Z_k
\Bigg]dt+ \underbrace{ dM_k}_{\text{Stochastic term}}
\label{eq:Zk_three_terms}
\end{equation}

The relation given by \eqref{eq:Zk_three_terms} is exact at finite-$N$ and has three distinct contributions.

\textit{The stochastic term:}
The last contribution to ~\eqref{eq:Zk_three_terms} is from the It\^o integral
\begin{equation}
  dM_k(t)=\frac{\iota k\sigma}{N}\sum_{i=1}^{N}e^{\iota k\theta_i(t)}\,dW_i(t),
  \label{eq:dM}
\end{equation}
which is an increment of order $dt^{1/2}$.
In the It\^o convention the integrand $e^{\iota k\theta_i(t)}$ is evaluated at the left end point of each time interval, rendering it independent of the increment $dW_i(t)$. The covariance structure follows from the multiplication of independent Wiener processes,
\begin{equation*}
dW_i\,dW_j=\delta_{ij}\,dt,\qquad dW_i\,dt=(dt)^{3/2} \longrightarrow 0.
  \label{eq:ito_table}
\end{equation*}
Using this, we can write the covariances for $dM_k$ as:
  $dM_k\,dM_{k'}
   =({(\iota k\sigma)(\iota k'\sigma)}/{N^2})\sum_{i,j}e^{\iota k\theta_i}e^{\iota k'\theta_j}\,dW_i\,dW_j \nonumber \\
    =-({kk'\sigma^2}/{N})\,Z_{k+k'}\,dt$,
Writing $dM_k=\xi_k\,dt$ with $\xi_k=(\iota k\sigma/N)\sum_ie^{\iota k\theta_i}\eta_i$ from ~\eqref{eq:dM}, the Stochastic differential equation (SDE) ~\eqref{eq:Zk_three_terms} takes the form $\dot{Z_k} = G_k\{Z_k\} + \xi(t)$ where $G_k$ is the quantity in the square brackets in \eqref{eq:Zk_three_terms}, and the noise covariances follow as:
\begin{equation}
  \langle\xi_k(t)\,\xi_{k'}(t')\rangle =-\delta(t-t')\,\frac{kk'\sigma^2}{N}\,Z_{k+k'}(t),
\label{eq_corr}
\end{equation}
with $\langle\xi_k(t)\rangle =0$. For $t\neq t'$ the correlations \eqref{eq_corr} vanish by independence of increments.
The fluctuations of $Z_k$ are therefore of order $\sigma k/\sqrt N$ and vanish as $N\to\infty$, recovering the Fokker-Planck description. This is also the structure of the Dean-Kawasaki noise considered in ~\cite{Buendia2025}.
\begin{figure}{b}
    \centering
    \includegraphics[width=\linewidth]{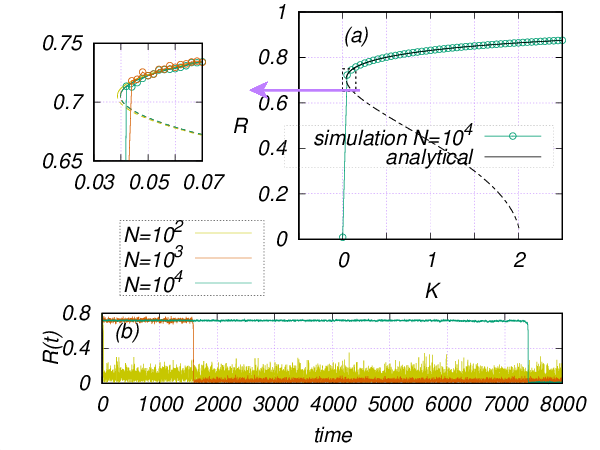}
    \caption {\textbf{Comparison of analytics with numeric.} (a) Numerical simulation of ~\eqref{eq_model_discrete}. Black dashed (solid) line represents  unstable (stable) fixed point of \eqref{eq_R_dot}. Top left panel is zoomed view of (a) near the fold. (b)  $R(t)$  depicting finite-$N$ fluctuations and abrupt desynchronization at $K = 0.045$, $\Delta=1$, $K_2=8$, $\sigma=\sqrt{0.02}$.}
    \label{fig2}
\end{figure}

\textit{Frequency term:}
The frequency contribution to ~\eqref{eq:Zk_three_terms} is $\iota k\,\Omega_k$, with $\Omega_k=N^{-1}\sum_{j}\omega_je^{\iota k\theta_j}$. Unlike the other terms, it is not a function of $\{Z_k\}$ alone, because each oscillator is weighted by its own quenched frequency. To achieve a closed form, we take $N\to\infty$ limit and group the oscillators by their natural frequency $\omega$. Let $a_k(\omega,t)=\langle e^{\iota k\theta}\rangle_\omega$ be the $k$-$th$ moment of the oscillators with frequency $\omega$, so that $|a_k|\le1$.

Applying the It\^o expansion to a population with given $\omega$, the noise averages out for $N\to\infty$ and
\begin{equation}
\partial_t a_k=\Big(\iota k\omega-\frac{\sigma^2k^2}{2}\Big)a_k+\frac{k}{2}\big(h\,a_{k-1}-h^{*}a_{k+1}\big).
\label{eq:ak_eq}
\end{equation}
Averaging ~\eqref{eq:ak_eq} over $g(\omega)$ gives back the deterministic parts of ~\eqref{eq:Zk_three_terms}. As in the OA theory \cite{Ott2008}, we take $a_k(\omega,0)$ to be analytic in the upper half of the complex $\omega$-plane. This holds when the initial phases are independent of $\omega$. Since $\omega$ enters in ~\eqref{eq:ak_eq} only through the term $\iota k\omega\,a_k$, while $h$ and the diffusion term are independent of $\omega$, analytic form and the bound $|a_k|\le1$ in the upper half-plane are preserved at all times \cite{Ott2008}.

We next take the Lorentzian frequency distribution $g(\omega)=\frac{\Delta}{\pi}\big[(\omega-\omega_0)^2+\Delta^2\big]^{-1}$, which has a single pole $\omega_+=\omega_0+\iota\Delta$ in the upper half-plane with residue $1/2\pi\iota$. Closing the contour then gives $Z_k=a_k(\omega_+,t)$. For $I_k$ the integrand falls only as $1/\omega$, because the Lorentzian has no first moment. Therefore, $I_k$ is not absolutely convergent, and we define it as the symmetric limit $\int_{-R}^{R}d\omega$, $R\to\infty$. For the same reason the decay of $g$ alone does not remove the large semicircle. It vanishes because $a_k$ depends on $\omega$ through factors $e^{\iota k\omega u}$ with $u\ge0$ (from the time evolution in ~\eqref{eq:ak_eq}), which decays exponentially in the upper half-plane (Appendix A2). Understanding physically, the oscillators with $|\omega|\gtrsim1/t$ have de-phased thereby do not give any net contribution. We therefore get
$Z_k=a_k(\omega_+,t),\quad \text{and} \quad I_k=\omega_+\,a_k(\omega_+,t)=\omega_+Z_k$,
The frequency term closes as
$\iota k\,\Omega_k\;\longrightarrow\;\iota k\,\omega_+Z_k=\big(\iota k\omega_0-k\Delta\big)Z_k$,
and \eqref{eq:Zk_three_terms} becomes
$dZ_k=G_k dt+dM_k$.

\textit{Radial and phase components:}
To study the amplitude and phase dynamics of the order parameters, we write $Z_k=R_ke^{\iota\psi_k}$. Since $\ln Z_k=\ln R_k+\iota\psi_k$ is analytic in $Z_k$, a single application of It\^o's lemma yields $d\ln R_k+\iota\,d\psi_k=dZ_k/Z_k-(dZ_k)^2/2Z_k^2$, with $(dZ_k)^2=(dM_k)^2$ fixed by the covariances above. A second application to $R_k=e^{\ln R_k}$ determines the radial equation. The noise is projected onto the radial and tangential directions, $\xi_{R,k}\,dt=\mathrm{Re}[e^{-\iota\psi_k}dM_k]$ and $R_k\,\xi_{\psi,k}\,dt=\mathrm{Im}[e^{-\iota\psi_k}dM_k]$ (Appendix A3). A derivation of such coordinate transformation is also provided in ~\cite{Buendia2025}. In the It\^o sense, the equations after coordinate transformation, are

\begin{subequations}
\begin{align}
\dot R_k &= C_{R_{k,k\pm 1}}
+\frac{\Lambda_{R,k}}{N}+\xi_{R,k},
\label{eq:Rk-general}\\
\dot\psi_k &= C_{\Psi_{k,k\pm 1}}
+\frac{\Lambda_{\psi,k}}{N}+\xi_{\psi,k},
\label{eq:psik-general}
\end{align}
\end{subequations}
with $N$ independent drifts $C$ given in Appendix A3. The terms $\Lambda/N$ in \eqref{eq:Rk-general}-\eqref{eq:psik-general} are the It\^o drifts generated by the change of variables fto the Polar coordinates,
$\Lambda_{R,k}=\frac{k^2\sigma^2}{4R_k}(1+\mathrm{Re}[Z_{2k}e^{-2\iota\psi_k}]),\,
\Lambda_{\psi,k}=\frac{k^2\sigma^2}{2R_k^2}\,\mathrm{Im}[Z_{2k}e^{-2\iota\psi_k}]$.
The equal-time covariances of $\xi$ are given by
\begin{align*}
\langle\xi_{R,k}(t)\xi_{R,k'}(t')\rangle
&=\delta(t-t')\frac{kk'\sigma^2}{2N} \text{Re}
\left[A_{kk'}^- -A_{kk'}^+\right],\\
\langle\xi_{\psi,k}(t)\xi_{\psi,k'}(t')\rangle
&=\delta(t-t')\frac{kk'\sigma^2}{2NR_kR_{k'}}
\text{Re}\left[A_{kk'}^- + A_{kk'}^+\right],\\
\langle\xi_{R,k}(t)\xi_{\psi,k'}(t')\rangle
&=-\delta(t-t')\frac{kk'\sigma^2}{2NR_{k'}}
\mathrm{Im}(A_{kk'}^-+A_{kk'}^+), 
\end{align*}

with $A_{kk'}^\pm=Z_{k\pm k'}e^{-i(\psi_k\pm\psi_{k'})}$. The noise amplitudes are $\mathcal{O}(N^{-1/2})$, and both $\Lambda/N$ and the noise terms vanish as $N\to\infty$. The polar form is singular at $R_k=0$, but it does not matter near the fold where $R_k$ remains finite. For $k=1$ and $Z_2=Z_1^2$ (the OA manifold), $\Lambda_{\psi,1}=0$ and $\xi_{R,1}$, $\xi_{\psi,1}$ are uncorrelated, and ~\eqref{eq:Rk-general} reduces to an independent Langevin equation in the synchronization amplitude $R$;
\begin{equation}
    \dot{R} = f(R) + \epsilon g_1(R) + \sqrt{ \epsilon (1-R^2)}\eta(t),
\label{eq_R_dot}
\end{equation}
with $\epsilon = \sigma^2/2N $, $g_1(R) = (1+R^2)/2R$, $f(R) = -(\Delta + \sigma^2/2)R + (K/2)(R-R^3) + (K_2/2)(R^3 - R^5)$ and $\langle \eta(t)\eta(t')  \rangle = \delta (t-t') $. 
The collective phase evolves as $\dot\Psi=\omega_0+\xi_\Psi$. Consequently, with this level of approximation, the $R$ evolve independently of the collective phase, which undergoes uniform rotation at frequency \(\omega_0\) with finite-size stochastic fluctuations. The amplitude dynamics retain their dependence on higher harmonics, reflecting the hierarchical coupling between the order-parameters.

\begin{figure}[!t]
    \centering    
\includegraphics[width=0.5\textwidth]{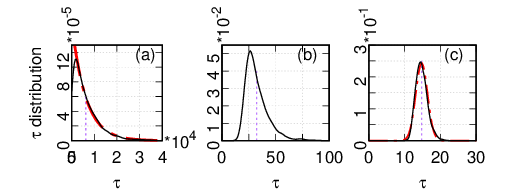}
\vspace{-0.5cm}
    \caption{{\bf Distribution of escape times:} (a) Approximately exponential statistics in the high-barrier regime, (b) crossover near the fold, and (c) approximately Gaussian statistics on the deterministic side. Black lines show simulations, red dashed lines show: an exponential distribution with the numerical mean in (a), and a Gaussian distribution with the numerical mean and standard deviation in (c). }
    \label{fig3}
\end{figure}

The stationary solutions of~\eqref{eq_R_dot} agree closely with numerical simulations of \eqref{eq_model_discrete} (Fig.~\ref{fig2}; see Appendix A6 for the simulation protocol). Near the fold, for $K>K_c$, the synchronized state is metastable. Finite-$N$ fluctuations can drive the system across the unstable branch, leading to abrupt desynchronization (Fig.~\ref{schematic}). This is a stochastic escape process, analogous to thermally activated escape over a potential barrier~\cite{Hanggi1986}.

\paragraph{\bf{Distribution of escape times:}}
The statistics of escape time evolve qualitatively across the deterministic transition point (fold) (inset of Fig.~\ref{fig2}). In the high-barrier regime, the synchronized state is separated from the desynchronized state by a potential barrier, and escape occurs through rare fluctuations that drive the system across the unstable state. This is the Kramers limit, where the escape-time distribution is approximately exponential~\cite{Hanggi1990}. In Fig.~\ref{fig3}(a), the numerical distribution closely resembles an exponential distribution with the same mean escape time, particularly in the long-time tail, indicating an approximately memoryless process with a constant escape rate.

As $K$ approaches the bifurcation point, the barrier becomes progressively shallower and deterministic drift begins to compete with stochastic escape. The distribution in this crossover regime exhibits a rapid rise at short times and a longer tail towards larger escape times (Fig.~\ref{fig3}(b)). In the crossover region \cite{Suman2026}, $K\lesssim K_c$, the barrier starts to disappear and trajectories leave the synchronized state through deterministic relaxation rather than a rare event. Fluctuations perturb the escape time around its deterministic value, leading to an approximately Gaussian distribution (Fig.~\ref{fig3}(c)). The transition from exponential to Gaussian statistics therefore reflects the crossover from noise activated escape to deterministic relaxation.
 \begin{figure}
    \centering
\includegraphics[width=\linewidth]{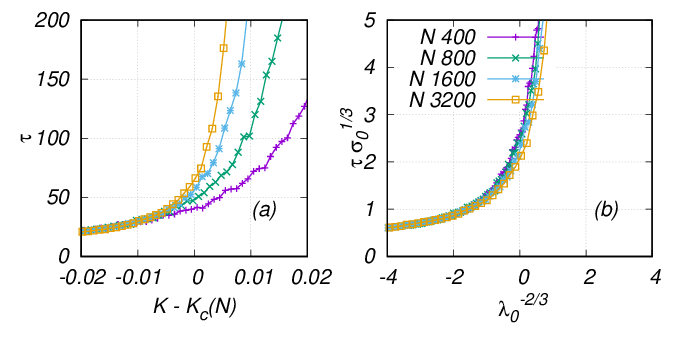}
\vspace{-0.5cm}
    \caption {{\bf Scaling of the mean escape time.} (a) Mean escape time $\tau$ as a function of $K-K_c(N)$, (b) Verification of scaling relation from ~\eqref{tau_scaling}}
    \label{fig4}
\end{figure}
The order parameter dynamics \eqref{eq_R_dot} is an Itô SDE 
characterizing the fluctuations due to finite-$N$ and the thermal noise. In the limit of $N \to \infty$, ~\eqref{eq_R_dot} depicts a saddle-node bifurcation at $R_s, K_s$ with $f(R_s,K_s) = 0$ and $f'(R_s,K_s) = 0$. At this point, the stable synchronized state and the unstable basin boundary between the synchronized and coherent states merge, corresponding to the abrupt desynchronization point where scale invariance can be observed in several macroscopic quantities. With a transformation of the coordinate system $x \to R - R_s$ and $\mu \to K - K_s$, \eqref{eq_R_dot} reduces to the saddle-node with stochastic terms given by a small quantity $\sigma_0 = \epsilon (1-R_s^2)$:
\begin{equation}
    \dot{x} = \mu_{eff} + Bx^2 + \epsilon \, x \,g_1'(R_s) + \sqrt{\sigma_0 (1+ \beta x)}\eta(t),
    \nonumber
\end{equation}
where all the parameters $B, \beta$ and $\mu_{eff}$ are obtained by a Taylor series expansion near $R_s,K_s$ (Appendix A4). Depending on the noise strength, this transformation shifts the effective bifurcation point by $\epsilon g_1'(R_s)$. The noise is additive in the lowest order and multiplicative in $\mathcal{O}(x)$. 
The multiplicative noise prefactor  can be removed exactly by a Lamperti transform \cite{Risken1989}. For the SDE in It\^o framework, 
    $dx = (\mu_{eff} + Bx^2 + \epsilon x g_1'(R_s))dt + h(x)dW_t$,
with $h(x) = \sqrt{\sigma_0(1+\beta x)}$, a transformation $u=p(x)$ such that $p'(x)h(x) = \sqrt{\sigma_0}$ maps the SDE into one with purely additive noise, at the cost of change in potential landscape and a further shift in the bifurcation point. The transformed SDE is again Taylor expanded to get a polynomial forms:
\begin{equation}
    \dot{u} = \epsilon_0  + \epsilon_1  u + \epsilon_2  u^2 + ... + \sqrt{\sigma_0} \eta,
\label{eq_poly}
\end{equation}
with $\epsilon_0 = \mu_{eff} - \sigma_0\beta /2$ and other $\epsilon_{n\geq 1}$ defined in Appendix A4. The Lamperti transform further adds a small Itô  correction to the effective bifurcation point but this can be neglected due to $\mathcal{O}(\sigma_0)$. This polynomial form can be analyzed using RG analysis following Hathcock \& Sethna \cite{Hathcock2021} where a coarse graining of time $\hat{t} = t/b$ and space $\hat{x}=bx$ is performed. As the time scale shrinks, the stochasticity is amplified, which this can be seen from the unit of the correlation function $\langle \hat{\eta}(\hat{t}) \hat{\eta}(\hat{t'}) \rangle = \delta (t/b - t'/b) = |b| \delta (t-t')$. Therefore,
    $\hat{\eta}(\hat{t}) = |b|^{1/2} \eta(t)$.

If the RHS of ~\eqref{eq_poly} is an eigenfunction of the RG, it will be scaled by a constant factor under the action of RG. Therefore, the drift coefficients scale as $\hat{\epsilon_n} = b^{2-n}\epsilon_n$ and the noise variance scales as $\hat{\sigma_0} = b^{3}\sigma_0$. This shows that $\epsilon_{n \ge 2}$ decays under RG flow and can be ignored as irrelevant. The coefficient $\epsilon_2$ scaling as $b^0$ is marginal and defines the RG fixed point.  The $\epsilon_1$ term is relevant but can be removed by a coordinate shift $ r = u - \epsilon_1 / 2 \epsilon_2$. This brings us again to the saddle-node normal form,  $ \dot{r} = \lambda_0 + \epsilon_2 r^{2} + \sqrt{\sigma_0} \eta(t)$,  with $\lambda_0 = \epsilon_0 + 3\epsilon_1^2/\epsilon_2$. This places the stochastic oscillator system at desynchronization transition in the universality class of noisy saddle-node bifurcation. Since the escape time should depend on all the system parameters,  $\tau(\epsilon_0, \epsilon_2, \sigma_0)$ must therefor scale like time: $    \tau(\lambda_0, \epsilon_2, \sigma_0) = b \hat{\tau}(b^2 \lambda_0, \epsilon_2, b^{3}\sigma_0)$.
 This scaling should hold for any $b$, therefore we choose it to fix at $b^{3}\sigma_0 = 1$. Consequently,
 \begin{equation}
     \tau(\lambda_0, \epsilon_2, \sigma_0) =\sigma_0^{-1/3} \Gamma (\frac{\lambda_0}{\sigma_0^{2/3}} ).
     \label{tau_scaling}
 \end{equation}
 Where, $\Gamma$ is the universal scaling function for noise activated escape from the saddle-node and the ratio $\alpha = \lambda_0/\sigma_0^{2/3} $ is the dimensional scaling variable.  In Fig.~\ref{fig4}, we verify the scaling relation \eqref{tau_scaling} with $\tau \sigma_0^{1/3}$ plotted as a function of $\lambda_0/\sigma_0^{2/3}$.

\paragraph{\bf{Beyond the Ott–Antonsen closure:}} For \(\sigma\neq 0\), the OA manifold, \(Z_k=Z^k\), is no longer invariant. This is because phase diffusion damps the \(k\)-th harmonic at a rate \(k^2\sigma^2/2\), incompatible with the OA relation. Consequently, the phase distribution evolves away from the OA manifold, raising the question of whether this deviation affects the escape-time scaling. To address this, we employ the circular-cumulant representation \cite{Tyulkina2018}, defined through the generating function $m\,\partial_m \ln F(m,t) = \sum_{n\ge 1}\chi_n(t)\,m^n$ with $F(m,t) = \langle \exp(m e^{\iota\theta}) \rangle$. Truncation at \(\chi_{n \geq 3}=0\) closes the drift up to \(O(\sigma^4)\), whereas the OA closure is accurate only up to \(O(\sigma^2)\). More generally, \(|\chi_m|\sim\sigma^{2(m-1)}\). The first two cumulants are \(\chi_1=Z_1\equiv Z\) and \(\chi_2=Z_2-Z^2\), where \(\chi_2\) quantifies the deviation from the OA manifold. Their evolution is given by
\begin{align}
\dot{Z} &=L_Z \, Z+\frac12\big(\hat{h}-\hat{h}^*Z^2-\hat{h}^*\chi_2\big)+\xi_1 ,
 \nonumber\\
\dot{\chi}_2 &=2L_{\chi_2}\, \chi_2-2\hat{h}^*Z\chi_2-\sigma^2Z^2 +\frac{\sigma^2}{N}\big(Z^2+\chi_2\big) + \xi_{\chi_2},
\label{eq_cum_chi}
\end{align}
where $\hat h=KZ+K_2(Z^2+\chi_2)Z^*$, $L_Z = \iota\omega_0-\Delta-\frac{\sigma^2}{2}$ $L_{\chi_2} = \iota\omega_0-\Delta-\sigma^2$, $\xi_{\chi_2} = \xi_2 - 2Z\xi_1$ and $\xi_k=dM_k/dt$ \eqref{eq:dM}. The term $-\sigma^2Z^2$ arises from the difference between the diffusion-induced damping rates of $Z_2$ and $Z^2$, driving the dynamics away from the OA manifold; frequency heterogeneity, through $\Delta$, counteracts this deviation. Although the mean of $\chi_2$ is small, its fluctuations are comparable to those of $Z$, and therefore cannot be neglected apriori.

We next examine whether this additional degree of freedom modifies the escape dynamics. The amplitude dynamics obtained from ~\eqref{eq_cum_chi} is two-dimensional, involving $R$ and \(\operatorname{Re}(\chi_2e^{-2i\psi})\); the imaginary part is a stable mode and decouples from the slow dynamics near the fold. In the thermodynamic limit, the Jacobian at the fold has one zero eigenvalue, while the other remains negative and of order $\Delta$. Thus, the dynamics near the fold separates into a slow mode governed by $R$ and a fast mode associated with $\chi_2$, which rapidly follows $R$. Since the noise in $\chi_2$ acts only through this fast mode, it does not contribute to the slow dynamics at leading order. Projecting onto the slow direction similarly reduces to the noisy saddle-node normal form  $\dot x = \lambda_0 + \epsilon_2 x^2 + \sqrt{\sigma_0} \eta(t)$
as obtained under the OA closure. Hence, the escape-time scaling in ~\eqref{tau_scaling} remains valid (Appendix A5), demonstrating that the leading universal behavior is governed by the slow dynamics near the fold rather than by the invariance of the OA manifold.

\paragraph{\bf{Discussion:}}  Applying Itô’s lemma to the Kuramoto–Daido order parameters yields a hierarchy of stochastic equations with state-dependent noise covariance that scales as \(1/N\). The combined effects of frequency heterogeneity and triadic coupling generate a fold bifurcation away from the incoherent state. Beyond this fold, the synchronized state becomes metastable, and finite-size fluctuations eventually drive the system out of synchrony. The escape-time distribution is approximately exponential in the high-barrier (Kramer's) regime and becomes nearly Gaussian on the deterministic side.

Using a renormalization-group approach, we derive the mean escape-time scaling given in ~\eqref{tau_scaling}, with model-dependent coefficients absorbed into the rescaled variables. Direct numerical simulations support this scaling and demonstrate its robustness across both the OA and extended closures incorporating the second circular cumulant. While the fold marks the deterministic stability threshold, escape-time statistics quantify the fluctuation-induced loss of synchrony in its vicinity. The persistence of the scaling beyond the OA closure indicates that the leading critical behavior is governed by the slow dynamics near the fold, rather than by the invariance of the OA manifold.

Our analysis extends the understanding of finite-size effects near discontinuous synchronization transitions. It also supports earlier numerical observations that the leading universal scaling of susceptibility in the large-\(N\) limit can persist even when the exact dynamics deviate from the OA manifold \cite{Buendia2025}. More broadly, these results provide a framework for characterizing the lifetime and fluctuations of metastable synchronized states and for describing discontinuous desynchronization.

\section*{Acknowledgments:}
SJ and AS acknowledge SERB Power grant (SPF/2021/000136) from Government of India and Council of Scientific and Industrial Research (09/1022(12431)/2021-EMR-I), respectively.

\appendix

\section{A1 Mesoscopic reduction}
\label{sec:mesoscopic_reduction}

Starting from the oscillator model in Eqs.~(1)-(2), we derive the order-parameter dynamics in Eq.~(4).

We consider $N$ phase oscillators with pairwise coupling $K$, triadic
coupling $K_2$, and independent Gaussian white noise. The phase of
oscillator $i$ evolves as
\begin{align*}
d\theta_i=\left[\omega_i
 +\frac{K}{N}\sum_{j=1}^{N}\sin(\theta_j-\theta_i)
 +\frac{K_2}{N^2}\sum_{j,\ell=1}^{N}
       \sin(2\theta_j-\theta_\ell-\theta_i)\right]dt \\
 +\sigma\,dW_i ,
\end{align*}
where $\omega_i$ is its natural frequency and $dW_i\,dW_j=\delta_{ij}\,dt$.
We define the Kuramoto--Daido order parameters as
$Z_k=N^{-1}\sum_{j=1}^{N}e^{\iota k\theta_j}$, with $Z_0=1$ and
$\iota^2=-1$. The two coupling terms can be written as $\mathrm{Im}(he^{-\iota\theta_i})$.

To obtain the evolution of $Z_k$ for $k\geq1$, we apply It\^o's lemma to
each $e^{\iota k\theta_i}$. Since $(d\theta_i)^2=\sigma^2dt$, averaging
over the oscillators gives
\begin{equation*}
dZ_k=\frac{\iota k}{N}\sum_{i=1}^{N}e^{\iota k\theta_i}\,d\theta_i
     -\frac{k^2\sigma^2}{2}Z_k\,dt .
\end{equation*}
The coupling connects $Z_k$ to its two neighboring modes, since
\begin{equation*}
\frac{\iota k}{N}\sum_{i=1}^{N}e^{\iota k\theta_i}
                  \mathrm{Im}(he^{-\iota\theta_i})
 =\frac{k}{2}\big(hZ_{k-1}-h^*Z_{k+1}\big).
\end{equation*}

The frequency term depends on
$\Omega_k=N^{-1}\sum_i\omega_i e^{\iota k\theta_i}$.
For a Lorentzian distribution with center $\omega_0$ and half-width
$\Delta$, the continuum closure is established in the next section.
Using this closure and retaining the finite-$N$ noise gives
\begin{equation}
\label{eq:mesoscopic_zk}\tag{A1.1}
dZ_k=\underbrace{\Bigg[ {\iota k\,\Omega_k} + \frac{k}{2}\big(hZ_{k-1}-h^{*}Z_{k+1}\big) - \frac{\sigma^2 k^2}{2}Z_k \Bigg]}_{G_k}\,dt+dM_k ,
\end{equation}
where $\iota k\Omega_k = (\iota k\omega_0-k\Delta)Z_k$,  $h=KZ_1+K_2Z_2Z_1^*$ is the mean field coupling and
$dM_k=(\iota k\sigma/N)\sum_{i=1}^{N}e^{\iota k\theta_i}\,dW_i$
is the noise increment.

\section{A2 Closure of the frequency term}

To close the frequency term in Eq.~\eqref{eq:mesoscopic_zk}, we take the limit $N\to\infty$
and define $a_k(\omega,t)=\langle e^{\iota k\theta}\rangle_\omega$
as the $k$th moment of oscillators with natural frequency
$\omega$. For these oscillators,
$d\theta=[\omega+\mathrm{Im}(he^{-\iota\theta})]dt+\sigma\,dW$,
where $h=KZ_1+K_2Z_2Z_1^*$. Applying Itô's lemma gives
\begin{equation*}
d( e^{\iota k\theta} ) = \iota k e^{\iota k\theta }\, d\theta
-\frac{k^2}{2} e^{\iota k\theta} (d\theta)^2.
\end{equation*}
Using $(d\theta)^2=\sigma^2dt$ and
$ \mathrm{Im} (h e^{-\iota\theta} )=( he^{-\iota\theta} -h^* e^{\iota\theta})/(2\iota)$,
we obtain
\begin{align*}
d(e^{\iota k\theta}) = \Big[ \Big(\iota k\omega-\frac{\sigma^2k^2}{2}\Big)e^{\iota k\theta}+\frac{k}{2}\big(h e^{\iota(k-1)\theta}-h^*e^{\iota(k+1)\theta}\big)\Big]dt \\ +\iota k\sigma e^{\iota k\theta}\,dW.
\end{align*}
Averaging at fixed $\omega$, the Itô noise increment has
zero mean, whereas its quadratic contribution
$-\sigma^2k^2a_k/2$ remains. Thus,
\begin{equation}
\label{eq:ak_frequency}\tag{A2.1}
\partial_t a_k = \Big(\iota k\omega-\frac{\sigma^2k^2}{2}\Big)a_k
+ \frac{k}{2} \big( h a_{k-1}-h^*a_{k+1} \big),
\end{equation}

Equation~\eqref{eq:ak_frequency} is Eq.~(7) of the main text.

where $h=KZ_1+K_2Z_2Z_1^*$ and $a_0=1$.
For a prescribed bounded $h(t)$, this hierarchy is linear
in the moments. Using the integrating factor
$e^{-(\iota k\omega-\sigma^2k^2/2)t}$, the solution of
Eq.~\eqref{eq:ak_frequency} is
\begin{align*}
a_k(\omega,t) =& e^{(\iota k\omega-\sigma^2k^2/2)t} a_k(\omega,0) \nonumber \\
 +& \frac{k}{2}\int_0^t ds\,
e^{(\iota k\omega-\sigma^2k^2/2)(t-s)}
[h a_{k-1}-h^*a_{k+1}]_s.
\end{align*}
Since the frequency enters only through \(e^{\iota k\omega u}\), with \(u\geq0\), the Duhamel iteration preserves analyticity in the upper half-plane. The diffusion term ensures convergence of the iteration for bounded \(h\). Thus, \(a_k(\omega,t)\) is analytic and bounded in the upper half-plane. Since \(|a_k|\leq1\) on the real axis, the maximum modulus principle gives \(|a_k|\leq1\) throughout the upper half-plane.

For the Lorentzian distribution
\begin{equation*}
g(\omega)=\frac{\Delta}{\pi[(\omega-\omega_0)^2+\Delta^2]},
\end{equation*}
the only pole in the upper half-plane is \(\omega_+=\omega_0+i\Delta\). Closing the contour in the upper half-plane gives
\begin{equation*}
Z_k=\int_{-\infty}^{\infty}g(\omega)a_k(\omega,t)d\omega=a_k(\omega_+,t),
\end{equation*}
since the contribution from the semicircular arc vanishes as its radius tends to infinity.

For the frequency-weighted integral
\begin{equation*}
I_k=\int_{-\infty}^{\infty}\omega g(\omega)a_k(\omega,t)d\omega,
\end{equation*}
the integrand decays only as \(1/\omega\), so the vanishing of the semicircular contribution requires an additional argument. On a semicircle \(\omega=Se^{\iota \phi}\) and \(|a_{k\pm1}|\leq1\) give
\begin{equation*}
|a_k(Se^{\iota \phi},t)|\leq e^{-ktS\sin\phi}+k(K+K_2)\int_0^t du\,e^{-kuS\sin\phi}.
\end{equation*}
Consequently, for \(ktS>1\),
\begin{equation*}
\int_0^\pi |a_k(Se^{\iota\phi},t)|d\phi\leq\frac{\pi}{ktS}+\frac{\pi(K+K_2)}{S}[1+\ln(ktS)]\longrightarrow0.
\end{equation*}
As \(\omega g(\omega)\sim\Delta/(\pi\omega)\), this establishes that the semicircular contribution to \(I_k\) also vanishes for \(t>0\). The residue theorem then gives
\begin{equation*}
I_k=\omega_+a_k(\omega_+,t)=\omega_+Z_k.
\end{equation*}
Therefore, the frequency term closes as
\begin{equation*}
ik\Omega_k=ik\omega_+Z_k=(ik\omega_0-k\Delta)Z_k.
\end{equation*}

For frequency-independent initial conditions, the semicircular contribution need not vanish at $t=0$, therefore the closure shown above applies only for $t > 0$. 

\section{A3 Derivation of the radial and phase equations}

We transform Eq.~\eqref{eq:mesoscopic_zk} from $Z_k$ to the radial and phase variables $R_k$ and $\psi_k$ to obtain Eqs.~(8a)--(8b).
Starting from Eq.~\eqref{eq:mesoscopic_zk}, \(dZ_k=G_k\,dt+dM_k\), where \(G_k=(\iota k\omega_0-k\Delta-k^2\sigma^2/2)Z_k+\frac{k}{2}(hZ_{k-1}-h^*Z_{k+1})\). Writing \(Z_k=R_ke^{\iota\psi_k}\), we apply Itô's lemma to \(\ln Z_k=\ln R_k+\iota\psi_k\):
\begin{equation*}
d\ln Z_k=\frac{dZ_k}{Z_k}-\frac{(dZ_k)^2}{2Z_k^2}.
\end{equation*}
Since \((dZ_k)^2=(dM_k)^2=-(k^2\sigma^2/N)Z_{2k}\,dt\), the second-order term generates a finite-\(N\) drift. We resolve the complex noise into its radial and tangential components by defining \(e^{-\iota\psi_k}dM_k=(\xi_{R,k}+\iota R_k\xi_{\psi,k})dt\). The noise covariance in Eq.~\eqref{eq:mesoscopic_zk} then determines the correlations between these components. In particular, defining \(u_k=\xi_{R,k}dt\), \(v_k=R_k\xi_{\psi,k}dt\), and \(A_{kk'}^\pm=Z_{k\pm k'}e^{-\iota(\psi_k\pm\psi_{k'})}\), we obtain
\begin{equation*}
\begin{aligned}
(u_k+\iota v_k)(u_{k'}+\iota v_{k'})&=-\frac{kk'\sigma^2}{N}A_{kk'}^+\,dt,\\
(u_k+\iota v_k)(u_{k'}-\iota v_{k'})&=\frac{kk'\sigma^2}{N}A_{kk'}^-\,dt.
\end{aligned}
\end{equation*}
Separating the real and imaginary parts gives the noise covariances
\begin{align}
\langle\xi_{R,k}(t)\xi_{R,k'}(t')\rangle&=\delta(t-t')\frac{kk'\sigma^2}{2N}\mathrm{Re}(A_{kk'}^--A_{kk'}^+), \nonumber \\
\langle\xi_{\psi,k}(t)\xi_{\psi,k'}(t')\rangle&=\delta(t-t')\frac{kk'\sigma^2}{2NR_kR_{k'}}\mathrm{Re}(A_{kk'}^-+A_{kk'}^+), \nonumber  \\
\langle\xi_{R,k}(t)\xi_{\psi,k'}(t')\rangle&=-\delta(t-t')\frac{kk'\sigma^2}{2NR_{k'}}\mathrm{Im}(A_{kk'}^-+A_{kk'}^+). \nonumber
\end{align}

The imaginary part of \(d\ln Z_k\) directly gives the phase equation,
\begin{equation}
\dot\psi_k=k\omega_0+\frac{k}{2R_k}\mathrm{Im}\left[e^{-\iota\psi_k}(hZ_{k-1}-h^*Z_{k+1})\right]+\frac{\Lambda_{\psi,k}}{N}+\xi_{\psi,k},
\label{eq:psi_final}
\tag{A3.1}
\end{equation}
where
\begin{equation*}
\Lambda_{\psi,k}=\frac{k^2\sigma^2}{2R_k^2}\mathrm{Im}(A_{kk}^+).
\end{equation*}
The real part of \(d\ln Z_k\), on the other hand, gives the equation for \(\ln R_k\). Applying Itô's lemma once more to \(R_k=e^{\ln R_k}\), we have \(dR_k=R_k\,d\ln R_k+\frac{R_k}{2}(d\ln R_k)^2\). From the radial noise covariance, the second-order contribution is
\begin{equation*}
(d\ln R_k)^2=\frac{k^2\sigma^2}{2NR_k^2}\left(1-\mathrm{Re}(A_{kk}^+)\right)dt.
\end{equation*}
Combining this correction with the finite-\(N\) drift arising from the logarithmic transformation gives
\begin{align*}
\frac{k^2\sigma^2}{2NR_k}\mathrm{Re}(A_{kk}^+)+\frac{k^2\sigma^2}{4NR_k}\left(1-\mathrm{Re}(A_{kk}^+)\right)\\
= \frac{k^2\sigma^2}{4NR_k}\left(1+\mathrm{Re}(A_{kk}^+)\right).
\end{align*}
The resulting radial equation is therefore
\begin{align}
\dot R_k =& -\left(k\Delta+\frac{k^2\sigma^2}{2}\right)R_k \nonumber \\ 
+& \frac{k}{2}\mathrm{Re}\left[e^{-\iota\psi_k}(hZ_{k-1}-h^*Z_{k+1})\right]+\frac{\Lambda_{R,k}}{N}+\xi_{R,k}  
\label{eq:R_final}
\tag{A3.2}
\end{align}
where
\begin{equation*}
\Lambda_{R,k}=\frac{k^2\sigma^2}{4R_k}\left(1+\mathrm{Re}(A_{kk}^+)\right).
\end{equation*}
Eqs.~\eqref{eq:psi_final}-\eqref{eq:R_final} give the radial and phase dynamics.

In particular, Eq.~\eqref{eq:R_final} gives the explicit radial dynamics in Eq.~(8a), while Eq.~\eqref{eq:psi_final} gives the phase dynamics in Eq.~(8b).

To recover the single-amplitude equation, we set $k=1$, write $Z_1=Re^{\iota\psi}$, and impose the Ott--Antonsen closure $Z_2=Z_1^2$. This gives
\begin{align*}
A_{11}^+ &=Z_2e^{-2\iota\psi} =R^2,\\ A_{11}^- &=Z_0=1,
\\ h &=(K+K_2R^2)Re^{\iota\psi}.
\end{align*}
The coupling contribution and the finite-$N$ radial drift therefore become
\begin{align*}
\frac{1}{2}\mathrm{Re}\!\left[e^{-\iota\psi}(h-h^*Z_2)\right]
=&\frac{1}{2}(K+K_2R^2)R(1-R^2),
\\
\frac{\Lambda_{R,1}}{N} = \frac{\sigma^2}{4NR}(1+R^2).
\end{align*}
The radial noise covariance reduces to
\begin{equation*}
\langle\xi_{R,1}(t)\xi_{R,1}(t')\rangle
=\frac{\sigma^2}{2N}(1-R^2)\delta(t-t').
\end{equation*}
Writing $\xi_{R,1}(t)=\sqrt{\epsilon(1-R^2)}\,\eta(t)$, with $\epsilon=\sigma^2/(2N)$ and $\langle\eta(t)\eta(t')\rangle=\delta(t-t')$, we obtain
\begin{equation*}
\begin{aligned}
\dot R={}&-\left(\Delta+\frac{\sigma^2}{2}\right)R
+\frac{K}{2}(R-R^3)+\frac{K_2}{2}(R^3-R^5)\\
&+\epsilon\frac{1+R^2}{2R}
+\sqrt{\epsilon(1-R^2)}\,\eta(t).
\end{aligned}
\end{equation*}
Identifying the first three terms as $f(R)$ and $(1+R^2)/(2R)$ as $g_1(R)$ recovers Eq.~(9).


\section{A4 All the transformations leading to the escape-time scaling}

Starting from the amplitude dynamics in Eq.~(9), we detail the transformations leading to the polynomial form in Eq.~(10) and the escape-time scaling in Eq.~(11).

We expand the radial dynamics around the fold \((R_s,K_s)\) by introducing \(x=R-R_s\) and \(\mu=K-K_s\). The fold location is determined by
\begin{equation*}
f(R_s,K_s)=0,\qquad \partial_{R}f(R_s,K_s)=0.
\end{equation*}
Expanding the deterministic drift around the fold and retaining only the leading order terms gives:
\begin{equation*}
\mu_{\rm eff}=\left.\partial_K f(R,K)\right|_{K_s, R_s}\mu+\epsilon g_1(R_s),\qquad B=\frac{1}{2}f''(R_s).
\end{equation*}
The noise variance at the fold and its state dependence are characterized by
\begin{equation*}
\sigma_0=\epsilon(1-R_s^2),\qquad \beta=-\frac{2R_s}{1-R_s^2}.
\end{equation*}
The resulting SDE takes the form
\begin{equation*}
\dot x=\mu_{\rm eff}+Bx^2+\epsilon g_1'(R_s)x+\sqrt{\sigma_0(1+\beta x)}\,\eta(t).
\end{equation*}

To eliminate the multiplicative noise, we introduce the Lamperti transformation
\begin{equation*}
u=\frac{2}{\beta}\left(\sqrt{1+\beta x}-1\right),\qquad x=u+\frac{\beta}{4}u^2.
\end{equation*}
For the locally truncated SDE above, Itô's lemma gives the transformed drift
\begin{equation*}
\dot u=\frac{\mu_{\rm eff}+a x+B x^2-\beta\sigma_0/4}
{1+\beta u/2}+\sqrt{\sigma_0}\,\eta(t),
\qquad a=\epsilon g_1'(R_s),
\end{equation*}
where $x=u+\beta u^2/4$. Expanding to quadratic order gives
\begin{equation*}
\dot u=\epsilon_0+\epsilon_1u+\epsilon_2u^2+\sqrt{\sigma_0}\,\eta(t),
\end{equation*}

This is the polynomial form of Eq.~(10) retained upto quadratic order.

where the coefficients of this expansion are
\begin{equation*}
\begin{aligned}
\epsilon_0&=\mu_{\rm eff}-\frac{\beta\sigma_0}{4},\\
\epsilon_1&=\epsilon g_1'(R_s)-\frac{\beta}{2}\mu_{\rm eff}+\frac{\beta^2}{8}\sigma_0,\\
\epsilon_2&=B-\frac{\beta}{4}\epsilon g_1'(R_s)+\frac{\beta^2}{4}\mu_{\rm eff}-\frac{\beta^3\sigma_0}{16}.
\end{aligned}
\end{equation*}
At leading order near the fold, $\epsilon_2\simeq B$; the displayed corrections arise from transforming the locally truncated SDE. Here $\sigma_0=\epsilon(1-R_s^2)$ is the noise variance, so the noise amplitude is $\sqrt{\sigma_0}$ and $\langle\eta(t)\eta(t')\rangle=\delta(t-t')$. The linear term is eliminated by shifting \(r=u+\epsilon_1/(2\epsilon_2)\), reducing to the noisy saddle-node normal form
\begin{equation*}
\dot r=\lambda_0+\epsilon_2r^2+\sqrt{\sigma_0}\,\eta(t),\qquad \lambda_0=\epsilon_0-\frac{\epsilon_1^2}{4\epsilon_2}.
\end{equation*}

We now apply the renormalization-group transformation \(\hat t=t/b\), \(\hat r=br\), and \(\hat\eta=|b|^{1/2}\eta\). The corresponding coefficients transform as
\begin{equation*}
\hat\lambda_0=b^2\lambda_0,\qquad \hat\epsilon_2=\epsilon_2,\qquad \sqrt{\hat\sigma_0}=b^{3/2}\sqrt{\sigma_0}.
\end{equation*}
Choosing \(b=\sigma_0^{-1/3}\) fixes the noise amplitude and gives the escape-time scaling relation
\begin{equation*}
\tau=\sigma_0^{-1/3}\Gamma\left(\frac{\lambda_0}{\sigma_0^{2/3}}\right),
\end{equation*}
where \(\Gamma\) is the universal scaling function for escape near a noisy saddle-node bifurcation.

\section{A5 Mapping of noise in $Z_k$ onto the cumulant equations}

Here we transform Eq.~(4) into the two-cumulant equations and examine how their slow dynamics connects to the scaling law in Eq.~(11).

The finite-\(N\) hierarchy in Eq.~\eqref{eq:mesoscopic_zk} can be expressed in terms of circular cumulants, defined through
\begin{equation*}
m\partial_m\ln F(m,t)=\sum_{n\geq1}\chi_n m^n,\qquad F(m,t)=\left\langle e^{me^{\iota\theta}}\right\rangle.
\end{equation*}
The first two cumulants are \(\chi_1=Z_1\equiv Z\) and \(\chi_2=Z_2-Z^2\). Using \(Z_2=Z^2+\chi_2\) and \(Z_3=Z^3+3Z\chi_2+2\chi_3\), and truncating at \(\chi_n=0\) for $n\geq 3$, Eqs. \eqref{eq:mesoscopic_zk} gives
\begin{widetext}

\begin{equation*}
dZ=\left[\left(\iota\omega_0-\Delta-\frac{\sigma^2}{2}\right)Z+\frac{1}{2}\left(h-h^*Z^2-h^*\chi_2\right)\right]dt+dM_1,
\end{equation*}
\begin{equation*}
\begin{aligned}
d\chi_2={}&\Big[2(\iota\omega_0-\Delta-\sigma^2)\chi_2-2h^*Z\chi_2-\sigma^2Z^2 +\frac{\sigma^2}{N}(Z^2+\chi_2)\Big]dt+dM_\chi.
\end{aligned}
\end{equation*}
\end{widetext}
These two stochastic equations give Eq.~(12), $dM_1=\xi_1\,dt$ and $dM_\chi=(\xi_2-2Z\xi_1)\,dt$, with the mean field denoted by $\hat h$ there.

where \(h=KZ+K_2(Z^2+\chi_2)Z^*\) and \(dM_\chi=dM_2-2Z\,dM_1\). The noise covariances follow directly from Eq. \eqref{eq:mesoscopic_zk}:
\begin{equation*}
dM_1\,\overline{dM_1}=2 \epsilon dt,\qquad dM_1dM_1=-2 \epsilon (Z^2 + \chi_2)dt,
\end{equation*}
and 
\begin{align*}
  \dd M_\chi\,\overline{\dd M_1}&=\dd M_2\overline{\dd M_1}-2Z\,\dd M_1\overline{\dd M_1} \\
  &=(4\epsilon Z-4\epsilon Z)\,\dd t=0,\\
  \dd M_\chi\,\dd M_1&=\dd M_2\dd M_1-2Z\,\dd M_1\dd M_1\\ &=-4\epsilon\,(Z_3-ZZ_2)\,\dd t=-8\epsilon\,Z\chi_2\,\dd t,\\ 
  \dd M_\chi\,\overline{\dd M_\chi}&=\big(8\epsilon-2Z^*\cdot4\epsilon Z-2Z\cdot4\epsilon Z^*+4|Z|^2\cdot2\epsilon\big)\dd t\\ 
  &=8\epsilon\,(1-|Z|^2)\,\dd t,\\  
  \dd M_\chi\,\dd M_\chi&=-8\epsilon\,(Z_4-2ZZ_3+Z^2Z_2)\,\dd t \\
  &=-8\epsilon\,(Z^2\chi_2+3\chi_2^2)\,\dd t .
\end{align*}
Thus, although \(\chi_2\) is small, its fluctuations are of the same order as those of \(Z\).

Writing \(Z=Re^{\iota\psi}\) and \(q=\chi_2e^{-2\iota\psi}\), we have \(Z_2e^{-2\iota\psi}=R^2+q\equiv w\). The imaginary part of \(q\) is a stable variable and decouples from the slow dynamics at the fold. Restricting to the real \((R,q)\) plane, the deterministic equations, in the limit \(N\to\infty\), become
\begin{align*}
\dot R &= R\left[\varphi(w)-\Delta-\frac{\sigma^2}{2}\right],\\ \dot q &= -\sigma^2R^2-2q\left[\Delta+\sigma^2+R^2(K+K_2w)\right],
\end{align*}
where \(\varphi(w)=\frac{1}{2}(1-w)(K+K_2w)\).

At a fixed point, the Jacobian has the form
\begin{equation*}
J=\begin{pmatrix}2R^2\varphi'(w)&R\varphi'(w)\\ \partial_R F_q&\partial_q F_q\end{pmatrix},
\end{equation*}
where \(F_q\) denotes the deterministic drift of \(q\). Since \(\partial_qF_q=-2(\Delta+\sigma^2+R^2g+K_2R^2q)<0\), with \(g=K+K_2w\), the second eigenvalue remains negative. The fold therefore occurs when \(\varphi'(w_s)=0\), giving
\begin{equation*}
w_s=\frac{K_2-K_s}{2K_2},\qquad \varphi(w_s)=\Delta+\frac{\sigma^2}{2}.
\end{equation*}
At this point, the first row of \(J\) vanishes, and the left eigenvector associated with the zero eigenvalue is \((1,0)\). Consequently, the slow dynamics is governed by \(R\), while \(q\) is a fast variable slaved to \(R\).

To obtain the reduced dynamics, let \(x=R_s-R\), \(\mu=K-K_s\), and denote by \(w^*(R)\) the value of \(w\) on the fast nullcline \(\dot q=0\). Near the fold,
\begin{equation*}
w-w_s=-(2R_s+r_q)x+O(x^2,\mu),\qquad r_q=\left.\frac{dq^*}{dR}\right|_s.
\end{equation*}
Using the identity
\begin{equation*}
\varphi(w;K)-\Delta-\frac{\sigma^2}{2}=\frac{1}{2}(1-w)\mu-\frac{K_2}{2}(w-w_s)^2,
\end{equation*}
the radial equation reduces, to leading order, to
\begin{align*}
\dot x &=\lambda_0+Bx^2+\xi_R(t),\\
\lambda_0 &=-\frac{R_s}{2}(1-w_s)(K-K_s),\\
B &=\frac{K_2R_s}{2}(2R_s+r_q)^2.
\end{align*}
The noise projected onto the slow direction is solely the radial noise, whose variance at the fold is
\begin{equation*}
\langle\xi_R(t)\xi_R(t')\rangle=\sigma_0\delta(t-t'),\qquad \sigma_0=\frac{\sigma^2}{2N}(1-w_s).
\end{equation*}
The noise associated with \(\chi_2\) acts only through the fast variable and does not contribute to the slow mode at leading order. Thus, the reduced dynamics has the same noisy saddle-node normal form as obtained under the Ott--Antonsen closure. The circular cumulant correction changes the non-universal coefficients \(R_s\), \(B\), and \(\sigma_0\), but not the universal escape-time scaling.

With $B$ playing the role of the quadratic coefficient $\epsilon_2$, this slow-mode reduction leads back to Eq.~(11).

\section{A6 Simulation protocol}
\label{sec:simulation_protocol}

We integrate Eq.~(2) using the Euler--Maruyama scheme with $dt=10^{-3}$, $\Delta=1$, $K_2=8$, and $\sigma=\sqrt{0.02}$. Natural frequencies are sampled from the Lorentzian distribution using quantiles and kept fixed across realizations for each $N$. Initially, $90\%$ of the oscillators share a common random phase, while the remaining $10\%$ have random phases in $[0,2\pi)$. The noise increments are $\sigma\sqrt{dt}\,\xi_i$, with independent standard normal variables $\xi_i$ sampled at each time step. The escape time is the first time $R$ falls below a threshold of $0.5$, and its average over realizations gives $\tau$.

For Fig.~2(a), $K$ is varied at $N=10^4$, starting each run independently without adiabatic continuation. Each run lasts $500$ time units, and $R(t)$ is averaged over the final $200$ for comparison with the stable and unstable fixed points of Eq.~(9) . For Fig.~2(b) $K=0.045$ and $N=10^2$, $10^3$, and $10^4$.

For Fig.~3, $N=1000$ and $3000$ realizations at each of $K-K_c=0.01$, $0.001$, and $-0.03$, corresponding to Figs.~3(a)--(c), respectively. The escape-time distributions are compared with an exponential distribution having the same mean in Fig.~3(a), and a Gaussian distribution having the same mean and standard deviation in Fig.~3(c). The choice in Fig.~3(b) corresponds to the crossover region near the fold.

For Fig.~4, we use $N=400$, $800$, $1600$, and $3200$, with $3000$ realizations for each $(N,K)$ near the fold. The mean escape time $\tau$ is considered as a function of $K-K_c(N)$ in Fig.~4(a). Using Eq.~(11), the same data are rescaled as $\tau\sigma_0^{1/3}$ against $\lambda_0/\sigma_0^{2/3}$ in Fig.~4(b), using the coefficients defined in the scaling analysis.

\bibliographystyle{apsrev4-2}
\bibliography{references}

\end{document}